\documentclass[conference,letterpaper,10pt]{IEEEtran}
\IEEEoverridecommandlockouts
\usepackage[T1]{fontenc}
\usepackage[cmex10]{amsmath}
\usepackage{amssymb,bm,cite,url}
\usepackage{xcolor}

\newtheorem{construction}{Construction}
\newtheorem{theorem}{Theorem}
\newtheorem{lemma}{Lemma}

\newcommand{\R}{\mathbb R}
\newcommand{\F}{\mathbb F}
\newcommand{\cC}{\mathcal C}

\newcommand{\cV}{\mathcal V}
\newcommand{\bldu}{{\mathbf{u}}}
\newcommand{\bldh}{{\mathbf{h}}}
\newcommand{\supp}{\operatorname{supp}}
\newcommand{\Span}{\operatorname{span}}
\newcommand{\dist}{\operatorname{dist}}
\newcommand{\conv}{\operatorname{conv}}
\newcommand{\tr}{\operatorname{tr}}
\newcommand{\ip}[2]{\langle #1,#2\rangle}
\newcommand{\e}{\bm e}
\newcommand{\h}{\bm h}

\renewcommand{\u}{\bm u}
\renewcommand{\v}{\bm v}
\newcommand{\x}{\bm x}
\renewcommand{\c}{\bm c}
\newcommand{\y}{\bm y}
\newcommand{\eps}{\bm\varepsilon}
\begin{document}
\title{Order-Optimal Bounds and Randomized Constructions for Analog Codes with Growing Redundancy\thanks{\normalsize This work was supported in part by the National Natural Science Foundation of China under Grant 12371523.}}
\author{\IEEEauthorblockN{Hengzhuo Li\IEEEauthorrefmark{1},
Zhengjie Jian\IEEEauthorrefmark{2}, Xin Wang\IEEEauthorrefmark{2},
and Hengjia Wei\IEEEauthorrefmark{1}}
\IEEEauthorblockA{\IEEEauthorrefmark{1}School of Mathematics and Statistics,
Xi'an Jiaotong University, Xi'an, China}
\IEEEauthorblockA{\IEEEauthorrefmark{2}Department of Mathematics,
Soochow University, Suzhou, China}
\IEEEauthorblockA{leeker0626@outlook.com, xc169130@gmail.com,
xinw@suda.edu.cn, hjwei05@gmail.com}}
\maketitle

\begin{abstract}
\normalsize
We study real linear analog codes against bounded background
perturbations and sparse outlying errors.
For a real linear code $\cC$, the parameter
$\Gamma_m(\cC)$ is crucial to the correction of $\tau$
outliers and the detection of $\sigma$ additional ones,
where $m=2\tau+\sigma$.
For every fixed integer $m\geq2$, we determine the
asymptotic order of the optimum $\Gamma_m(n,n-r)$
in two growing-redundancy regimes.
When $r=\Theta(\log n)$, we prove that
$\Gamma_m(n,n-r)=\Theta(n/\sqrt r)$.
When $r=\Theta(n^\alpha)$ for fixed $0<\alpha<1$,
we prove that $\Gamma_m(n,n-r)=\Theta(n/r)$.
In both regimes, we provide randomized constructions
that attain the optimal order.
The success probability is $1-O(n^{-2})$ in the
logarithmic regime and at least $1-e^{-c n^{1-\alpha}}$
in the polynomial regime for some constant $c>0$.
\end{abstract}


\section{Introduction}
The growing gap between processor and memory access speeds
can leave processors waiting for data, a bottleneck known
as the memory wall~\cite{WulfMcKee1995}.
Resistive crossbars mitigate this bottleneck by performing
analog vector--matrix multiplication directly in
memory~\cite{Huetal16,Huetal18}.
However, hardware imperfections can introduce computational
errors, motivating the use of analog error-correcting codes.

In Roth's framework for analog error-correcting
codes~\cite{Roth2019,Roth2020,Roth2023}, background
perturbations of magnitude at most $\delta$ are tolerated,
while sparse outliers of magnitude greater than $\Delta$
must be located or detected.
For a real linear $[n,k]$ code $\cC$ with height profile
$(h_m(\cC))_{m=0}^{n-1}$ (see Section~\ref{sec:model}
for its definition), let
$\Gamma_m(\cC)\triangleq 2h_m(\cC)+2$.
For $1\leq m=2\tau+\sigma<n$, the code $\cC$ can
correct $\tau$ outliers and detect $\sigma$ additional
ones if and only if
$\Delta/\delta\geq\Gamma_m(\cC)$~\cite{WeiRoth2024}.

Roth et al.~\cite{Roth2026} characterized $h_m(\cC)$
for a given real linear code $\cC$.
We consider the infimum of $\Gamma_m(\cC)$ over all
real linear $[n,n-r]$ codes $\cC$, denoted by
$\Gamma_m(n,n-r)$.
Li et al.~\cite{Li2026} determined the exact values of
$\Gamma_1(n,n-r)=2\lceil n/r\rceil$ and $\Gamma_2(n,n-2)=\csc^2\left(\pi/(2n)\right)$.
For every fixed $r\geq2$, their upper bound~\cite{Li2026} and the matching
lower bound of Jiang et al.~\cite{Jiang2026} yield
$\Gamma_2(n,n-r)=\Theta_r(n^{1+1/(r-1)})$.

The implicit constants depend on $r$, so this estimate
does not determine how the optimum scales when $r$ grows
with $n$.

For logarithmic redundancy, Wei and Roth~\cite[Corollary~14]{WeiRoth2024}
obtained $\Gamma_m(\cC)<\sqrt{8}\,n/\sqrt r$
for $r=2m^2\lceil\log(2n)\rceil$.
For polynomial redundancy, they used the
Kautz--Singleton construction~\cite[Corollary~16]{WeiRoth2024}
to obtain $\Gamma_m(\cC)=O(n/r)$ for
$n=q^{s+1}$ and $r=(s(m-1)+1)q$,
where $s\geq1$ is a fixed integer and $q$ is a
sufficiently large prime power.

The lower bound
$\Gamma_m(n,n-r)\geq\Gamma_1(n,n-r)=2\lceil n/r\rceil$
matches the known upper bounds in order for polynomial
redundancy, but leaves a multiplicative gap of order
$\sqrt{r}$ for logarithmic redundancy.
Moreover, the above constructions do not directly cover
all admissible pairs $(n,r)$ in either regime.

We determine the optimal order of $\Gamma_m(n,n-r)$
for all admissible pairs $(n,r)$ in both regimes.

\begin{theorem}\label{thm:log}
Let $m\geq 2$ be a fixed integer, and let $a$ and $b$
be fixed positive constants with $a<b$.
There exist positive constants $c_b$ and $C_{a,m}$
such that, for all sufficiently large $n$ and every
integer $r$ satisfying $a\log n\leq r\leq b\log n$,
\begin{equation}\label{eq:log}
c_b\frac{n}{\sqrt r}\leq\Gamma_m(n,n-r)
\leq C_{a,m}\frac{n}{\sqrt r}.
\end{equation}
\end{theorem}

In particular, Theorem~\ref{thm:log} establishes the
order optimality of the spherical construction of
Wei and Roth~\cite[Corollary~14]{WeiRoth2024}
at its prescribed redundancy.

\begin{theorem}\label{thm:poly}
Let $m\geq 2$ be a fixed integer, and let $\alpha$,
$a$, and $b$ be fixed constants with $0<\alpha<1$
and $0<a<b$.
Set $\ell\triangleq\lfloor1/\alpha\rfloor$ and
$L\triangleq\ell(m-1)+1$.
For all sufficiently large $n$ and every integer $r$
satisfying $an^\alpha\leq r\leq bn^\alpha$,
\begin{equation}\label{eq:poly}
2\left\lceil\frac nr\right\rceil
\leq\Gamma_m(n,n-r)\leq 8L\frac{n}{r}.
\end{equation}
\end{theorem}

Moreover, our randomized constructions attain the optimal
order with probability $1-O(n^{-2})$ for logarithmic
redundancy and at least $1-e^{-c n^{1-\alpha}}$ for
polynomial redundancy, where $c>0$ is a constant.

\section{Preliminaries}\label{sec:model}
Throughout this paper, all logarithms are natural.
Let $[n]\triangleq\{0,1,\ldots,n-1\}$, and let $\|\cdot\|$ denote the
Euclidean norm for vectors and the spectral norm for matrices.
For $\e\in\R^n$, let
$\supp_\Delta(\e)\triangleq\{j\in[n]:|e_j|>\Delta\}$ and
$\supp(\e)\triangleq\supp_0(\e)$. The received vector is
\[
\y=\c+\eps+\e,\qquad
\c\in\cC,\quad\|\eps\|_\infty\leq\delta,\quad
|\supp(\e)|\leq\tau+\sigma.
\]
\begin{samepage}
A $(\tau,\sigma)$-decoder returns either a set $D(\y)\subseteq[n]$ or
an error-detection symbol $\mathsf e$. It must satisfy:
\begin{enumerate}
\item if $|\supp(\e)|\leq\tau$, then $D(\y)\neq\mathsf e$ and
$D(\y)\subseteq\supp(\e)$;
\item whenever $D(\y)\neq\mathsf e$, we have
$\supp_\Delta(\e)\subseteq D(\y)$.
\end{enumerate}
Thus correction refers to locating the outliers above $\Delta$.
\end{samepage}

For a nonzero $\x\in\R^n$, arrange its coordinate magnitudes as
$|\x|_{(0)}\geq\cdots\geq|\x|_{(n-1)}$. For $0\leq m<n$, define its $m$-height and the $m$-height of the code $\cC$ as 
\[
h_m(\x)\triangleq\frac{|\x|_{(0)}}{|\x|_{(m)}},\qquad
h_m(\cC)\triangleq\sup_{\c\in\cC\setminus\{0\}}h_m(\c),
\]
where a zero denominator gives $+\infty$. 
Let $d(\cC)$ denote the minimum Hamming distance
of $\cC$. Then $\Gamma_m(\cC)<\infty$ if and only
if $m<d(\cC)$~\cite[Eq.~(2)]{WeiRoth2024}.

Regarding decoding, Roth~\cite{Roth2020,Roth2023} established
a necessary and sufficient condition for the existence of
a $(\tau,\sigma)$-decoder in terms of the height profile
of $\cC$.
This characterization identifies the key parameter
$\Gamma_m(\cC)\triangleq 2h_m(\cC)+2$, where
$m=2\tau+\sigma$, as the minimum attainable
ratio $\Delta/\delta$.
We recall this fundamental result below.

\begin{theorem}[{\cite[Thm.~1]{WeiRoth2024}}]
\label{thm:decoding-condition}
Let $\cC$ be a real linear $[n,k]$ code, and let
$\tau$ and $\sigma$ be nonnegative integers with
$\tau+\sigma>0$.
Given $\delta,\Delta>0$, a $(\tau,\sigma)$-decoder
for $(\cC,\Delta:\delta)$ exists if and only if
\begin{equation}
    \frac{\Delta}{\delta}
    \geq \Gamma_{2\tau+\sigma}(\cC)
    = 2h_{2\tau+\sigma}(\cC)+2.
    \label{eq:decoding-condition}
\end{equation}
\end{theorem}

 Define
\[
\Gamma_m(n,n-r)\triangleq
\inf_{\substack{\cC\subseteq\R^n, \dim\cC=n-r}}\Gamma_m(\cC).
\]
The parameter $\Gamma_m(\cC)$ is nondecreasing in $m$, and passing to a
nonzero subcode cannot increase it.

For a matrix $B$ with $n$ columns and $J\subseteq[n]$,
let $B_J$ consist of the columns indexed by $J$, and set
$J^c=[n]\setminus J$. For $t\in J$, let $\boldsymbol{e}_{J,t}$ be the
standard basis vector in $\R^{|J|}$ corresponding to $t$.

\begin{theorem}[Roth et al.~{\cite[Theorem~2]{Roth2026}}]
\label{thm:roth}
Let $G=[\bm g_0,\ldots,\bm g_{n-1}]$ be a generator matrix
of a real linear $[n,k]$ code $\cC$. If $1\leq m<d(\cC)$, then
\begin{equation}\label{eq:roth}
h_m(\cC)=
\max_{\substack{J\subseteq[n],|J|=m, t\in J}}
\ \min_{G_{J^c}\bm z=\bm g_t}\|\bm z\|_1,
\end{equation}
where $\bm z\in\R^{|J^c|}$.
\end{theorem}

Theorem~\ref{thm:roth} characterizes $h_m(\cC)$
via a generator matrix.
The next lemma gives an equivalent characterization
via a full-row-rank parity-check matrix
$H=[\h_0,\ldots,\h_{n-1}]\in\R^{r\times n}$ of $\cC$.

\begin{lemma}\label{lem:dual}
If $1\leq m<d(\cC)$, then
\begin{equation}\label{eq:dual}
\frac{\Gamma_m(\cC)}2
=\max_{\substack{J\subseteq[n], |J|=m,t\in J}}
\ \min_{H_J^T\u=\e_{J,t}}\|H^T\u\|_1.
\end{equation}
\end{lemma}
\begin{IEEEproof}
Fix $J$ and $t\in J$ as in~\eqref{eq:roth}, and define
$\bm w\in\R^n$ by $\bm w_J=\e_{J,t}$ and
$\bm w_{J^c}=-\bm z$. Since $G\bm w=\bm g_t-G_{J^c}\bm z$,
\[
G_{J^c}\bm z=\bm g_t
\quad\Longleftrightarrow\quad
\bm w\in\ker G=\operatorname{im}H^T.
\]
Thus each feasible $\bm z$ corresponds to a unique $\u\in\R^r$
with $\bm w=H^T\u$, and conversely. Equivalently,
\[
H_J^T\u=\e_{J,t},\qquad \bm z=-H_{J^c}^T\u.
\]
Since $m<d(\cC)$, the matrix $H_J$ has full column
rank, and hence both feasible sets are nonempty.
Under this bijection, we have
\[
\|H^T\u\|_1
=\|H_J^T\u\|_1+\|H_{J^c}^T\u\|_1
=1+\|\bm z\|_1.
\]

Taking minima and then maximizing over $J,t$ yields
Equation~\eqref{eq:dual} by Equations~\eqref{eq:roth}
and $\Gamma_m(\cC)=2h_m(\cC)+2$.
\end{IEEEproof}

We next recall two geometric results that will be
used to establish the lower bound in Theorem~1.
For symmetric matrices $A,B$, we write $A\preceq B$ if
$B-A$ is positive semidefinite.

Let $K\subseteq\mathbb{R}^r$ be an origin-symmetric convex
body containing the Euclidean unit ball $B_2^r$.
We say that $K$ is in John position if $B_2^r$ is
the maximum-volume ellipsoid contained in $K$.
The following lemma provides an equivalent characterization
of John position in terms of contact points.

\begin{lemma}[John's theorem~\cite{Ball1992}]
\label{lem:john}
$K$ is in John position if and only if, for some integer
$M\geq r$, there exist contact points
$\boldsymbol{u}_1,\ldots,\boldsymbol{u}_M
\in\partial K\cap\partial B_2^r$
and positive weights $c_1,\ldots,c_M$ such that
\[
    \sum_{j=1}^M c_j
    \boldsymbol{u}_j\boldsymbol{u}_j^T=I_r.
\]
Taking traces yields $\sum_{j=1}^M c_j=r$.
Moreover, $K$ and $B_2^r$ share supporting hyperplanes
at $\pm\boldsymbol{u}_j$.
Note that $\boldsymbol{u}_j$ is a unit vector, so
$\langle\boldsymbol{u}_j,\boldsymbol{x}\rangle$
is the signed scalar projection of $\boldsymbol{x}$
in the direction of $\boldsymbol{u}_j$.
Thus, the orthogonal projection of $K$ onto the line
spanned by $\boldsymbol{u}_j$ is exactly the segment
$[-\boldsymbol{u}_j,\boldsymbol{u}_j]$.
It follows that
\[
    \max_{\boldsymbol{x}\in K}
    |\langle\boldsymbol{u}_j,\boldsymbol{x}\rangle|=1,
    \qquad 1\leq j\leq M.
\]
\end{lemma}

Every origin-symmetric convex body can be put in John
position by an invertible linear
transformation~\cite[pp.~13--16]{Ball1997}.
And the following result of Batson et al.~\cite[Theorem~3.1]{BSS2012}
allows us to sparsify the above John decomposition.

\begin{lemma}
\label{lem:sparsification}
Let $d>1$ and let
$\widetilde{\u}_1,\ldots,\widetilde{\u}_{M_1}$
be unit vectors in $\R^r$ with positive weights
$c_1,\ldots,c_{M_1}$ satisfying
\[
\sum_{j=1}^{M_1}
c_j\widetilde{\u}_j\widetilde{\u}_j^T=I_r.
\]
Then there exist $M\leq dr$ vectors
$\u_1,\ldots,\u_M$ selected from
$\widetilde{\u}_1,\ldots,\widetilde{\u}_{M_1}$
and positive weights $a_1,\ldots,a_M$ such that
\[
I_r\preceq\sum_{j=1}^M a_j\u_j\u_j^T
\preceq
\frac{d+1+2\sqrt d}{d+1-2\sqrt d}I_r.
\]
\end{lemma}

For the upper bound in Theorem~2, we will make
use of disjunct matrices.
A binary matrix is said to be $d$-disjunct if, for any
column $t$ and any set of at most $d$ other columns,
there exists a row containing a $1$ in column $t$
and zeros in all the other specified columns.
The following lemma motivates the construction of
disjunct matrices with small maximum row weight.

\begin{lemma}[Wei and Roth~{\cite[Theorem~15]{WeiRoth2024}}]
\label{lem:disjunct}
Let $H_0$ be a binary $(m-1)$-disjunct matrix with
maximum row weight $\rho$ and a nontrivial kernel.
Then $\Gamma_m(\ker H_0)\leq 2\rho$.
\end{lemma}

To establish the upper bound for polynomial redundancy
in Section~IV, we will need the following
Kautz--Singleton construction~\cite{KautzSingleton1964},
\cite[Theorem~8]{WeiRoth2024}.

\begin{construction}[Kautz--Singleton]
\label{con:KS}
\normalfont
Let $m\geq 2$ be a fixed integer and suppose that
$r=\Theta(n^\alpha)$ for some fixed $0<\alpha<1$.
Let $\ell\triangleq\lfloor1/\alpha\rfloor$ and
$L\triangleq\ell(m-1)+1$.
In particular, $\alpha(\ell+1)>1$.
Let $x\triangleq\lfloor r/(2L)\rfloor$.

For all sufficiently large $n$, Bertrand's
postulate~\cite[Theorem~418]{HardyWright2008}
gives a prime $q_0$ with $x<q_0<2x$.
Since $q_0$ is an integer,
\begin{equation}\label{eq:q}
    \frac{r}{2L}<q_0<\frac{r}{L}.
\end{equation}
Thus, $Lq_0<r$.
Since $q_0=\Theta(n^\alpha)$ and
$\alpha(\ell+1)>1$, both $q_0\geq L$ and
$N\triangleq q_0^{\ell+1}\geq n$ hold for all
sufficiently large $n$.

Choose a set $\mathcal A\subseteq\F_{q_0}$
of $L$ distinct evaluation points.
Let $H^{\mathrm{KS}}$ be a binary matrix whose rows
are indexed by $(u,v)\in\mathcal A\times\F_{q_0}$
and whose columns are indexed by polynomials
$f\in\F_{q_0}[X]$ of degree at most $\ell$, with
\[
H^{\mathrm{KS}}_{(u,v),f}\triangleq
\begin{cases}
1,&f(u)=v,\\
0,&f(u)\neq v.
\end{cases}
\]
The matrix has $Lq_0$ rows and $N$ columns.
Each column $f$ contains exactly $L$ ones, one in
row $(u,f(u))$ for each $u\in\mathcal A$.

Now fix a row $(u,v)$ and write
$f(X)=a_0+a_1X+\cdots+a_\ell X^\ell$.
For each of the $q_0^\ell$ choices of
$a_1,\ldots,a_\ell$, there is exactly one value
of $a_0$ such that $f(u)=v$.
Hence each row has weight $q_0^\ell=N/q_0$.

Since two distinct polynomials agree on at most $\ell$
evaluation points, any $m-1$ other columns together
cover at most $\ell(m-1)<L$ ones in a given column.
Therefore, $H^{\mathrm{KS}}$ is $(m-1)$-disjunct.
\end{construction}

\section{Logarithmic Redundancy}\label{sec:log}
\subsection{Geometric Lower Bound}

Let $H$ be a full-row-rank parity-check matrix of $\cC$.
The zonotope generated by the columns of $H$ is defined as $Z_H\triangleq H[-1,1]^n
    =\sum_{i\in[n]}[-\h_i,\h_i].$
For any invertible matrix $P\in\R^{r\times r}$,
we have $\ker(PH)=\ker H$ and $Z_{PH}=PZ_H$.
Thus, by Lemma~\ref{lem:john}, we may assume without
loss of generality that $Z_H$ is in John position
throughout this subsection.

\begin{lemma}\label{lem:witness}
Let $H$ be a full-row-rank parity-check matrix of $\cC$
such that $Z_H$ is in John position.
If $\Gamma_m(\cC)<\infty$, then for every nonzero
$\bm b\in\R^n$ with $|\supp(\bm b)|\leq m$,
\begin{equation}\label{eq:witness}
    \Gamma_m(\cC)\geq
    \frac{2\|\bm b\|_\infty}{\|H\bm b\|}.
\end{equation}
\end{lemma}
\begin{IEEEproof}
By the definition of $Z_H$, for any $\u\in\R^r$,
we have
\begin{equation}\label{eq:support}
\begin{aligned}
    \max_{\bm z\in Z_H}\ip{\u}{\bm z}
    &=\max_{\bm x\in[-1,1]^n}
    \sum_{i\in[n]}x_i\ip{\u}{\h_i}\\
    &=\sum_{i\in[n]}|\ip{\u}{\h_i}|
    =\|H^T\u\|_1,
\end{aligned}
\end{equation}
where the second equality follows by maximizing
over each $x_i$ independently.
For $\u\neq\bm 0$, we have $\u/\|\u\|\in B_2^r\subseteq Z_H$.
Thus, Equation~\eqref{eq:support} gives
\[
    \|H^T\u\|_1\geq
    \left\langle\u,\frac{\u}{\|\u\|}\right\rangle=\|\u\|.
\]
Choose $t$ with $|b_t|=\|\bm b\|_\infty$ and an $m$-set
$J\supseteq\supp(\bm b)$. For every $\u$ satisfying
$H_J^T\u=\e_{J,t}$, we have
\[
    \|\bm b\|_\infty=|b_t|=|\ip{\u}{H\bm b}|
    \leq\|\u\|\|H\bm b\|
    \leq\|H^T\u\|_1\|H\bm b\|.
\]
Since $\Gamma_m(\cC)<\infty$, we have $d(\cC)>m$ and
hence $H\bm b\neq\bm 0$.
Minimizing over all such $\u$ and applying
Equation~\eqref{eq:dual} proves Equation~\eqref{eq:witness}.
\end{IEEEproof}

To exploit Equation~\eqref{eq:witness}, we seek distinct
$i,j\in[n]$ and large positive scalars $\alpha,\beta$
such that $\|\alpha\h_i-\beta\h_j\|$ is small.
We then take $\bm b\triangleq\alpha\e_i-\beta\e_j$,
so that $\|\bm b\|_\infty=\max\{\alpha,\beta\}$
and $\|H\bm b\|=\|\alpha\h_i-\beta\h_j\|$.
To obtain such a pair of rescaled columns, we combine
a sparsified John decomposition with a covering argument.

\begin{lemma}\label{lem:normalize}
If $Z_H$ is in John position, there exist $M\leq4r$
unit vectors $\u_j$ and positive weights $a_j$ such that
$I_r\preceq A\preceq9I_r$ for
$A\triangleq\sum_{j=1}^M a_j\u_j\u_j^T$.
Let $\xi(\x)\triangleq\sum_{j=1}^M a_j|\ip{\u_j}{\x}|$
and $\cV\triangleq\conv\{\pm A^{-1}\u_j:1\leq j\leq M\}$.
Then
\begin{equation}\label{eq:normalize}
    \sum_{i\in[n]}\xi(\h_i)\leq9r,\quad
    \x\in\xi(\x)\cV,\quad \|A^{-1}\u_j\|\leq1.
\end{equation}
\end{lemma}
\begin{IEEEproof}
Apply Lemma~\ref{lem:sparsification} with $d=4$ to the
John decomposition given by Lemma~\ref{lem:john}. This yields
$M\leq4r$ contact points $\u_j$ and positive weights $a_j$
with $I_r\preceq A\preceq9I_r$. At each contact point,
Lemma~\ref{lem:john} and Equation~\eqref{eq:support} give
$\sum_{i\in[n]}|\ip{\u_j}{\h_i}|=1$. Hence
\[
    \sum_{i\in[n]}\xi(\h_i)
    =\sum_{j=1}^M a_j=\tr A\leq9r,
\]
where the last inequality follows by taking traces
on both sides of $A\preceq 9I_r$.
Since $A\succeq I_r$, the matrix $A$ is invertible and
$\|A^{-1}\u_j\|\leq\|\u_j\|=1$ for all $j$.
By the definition of $A$, we obtain
\[
\begin{aligned}
    \x
    &=A^{-1}A\x
    =A^{-1}\left(
    \sum_{j=1}^M a_j\u_j\u_j^T
    \right)\x\\
    &=\sum_{j=1}^M
    a_j\ip{\u_j}{\x}A^{-1}\u_j.
\end{aligned}
\]

Since $a_j>0$ for all $j$, the sum of the absolute values
of the coefficients is
\[
    \sum_{j=1}^M \left|a_j\ip{\u_j}{\x}\right|
    =\sum_{j=1}^M a_j\left|\ip{\u_j}{\x}\right|
    =\xi(\x).
\]
Thus, for $\x\neq\bm 0$, the vector $\x/\xi(\x)$
is a convex combination of the vectors $\pm A^{-1}\u_j$.
Hence $\x\in\xi(\x)\cV$, which also holds for $\x=\bm 0$.
\end{IEEEproof}

By Equation~\eqref{eq:normalize}, at least $n/2$ indices
$i\in[n]$ satisfy $1/\xi(\h_i)\geq n/(18r)$ and
$\h_i/\xi(\h_i)\in\cV$.
Thus, in any cover of $\cV$ by fewer than $n/2$ balls,
at least one ball contains two of these normalized columns.

Let $\mathcal N(K,\varepsilon B_2^r)$ denote the minimum
number of translates of $\varepsilon B_2^r$ covering $K$.

\begin{lemma}\label{lem:cover}
Let $\cV\triangleq\conv\{\pm\v_1,\ldots,\pm\v_M\}$, where
$\|\v_j\|\leq1$. For every integer $\nu\geq1$,
\begin{equation}\label{eq:cover}
    \mathcal N(\cV,\nu^{-1/2}B_2^r)
    \leq\binom{2M+\nu-1}{\nu}.
\end{equation}
\end{lemma}
\begin{IEEEproof}
Fix $\bm x\in\cV$ and write
$
\{\bm w_1,\ldots,\bm w_{2M}\}
=\{\pm\v_1,\ldots,\pm\v_M\}.
$
By the definition of the convex hull, there exist
$p_1,\ldots,p_{2M}\geq0$ such that
\[
\sum_{j=1}^{2M}p_j=1,
\qquad
\bm x=\sum_{j=1}^{2M}p_j\bm w_j.
\]
Let $I$ be a random index with $\Pr\{I=j\}=p_j$,
and let $X\triangleq\bm w_I$.
Then $\mathbb EX=\bm x$ and $\|X\|\leq1$.
Let $X_1,\ldots,X_\nu$ be independent copies of $X$.

Since $\mathbb E(X_j-\bm x)=\bm0$, independence implies
$\mathbb E\langle X_i-\bm x,X_j-\bm x\rangle=0$
for $i\neq j$.
Consequently,
\begin{align*}
\mathbb E\left\|
\frac1\nu\sum_{j=1}^{\nu}(X_j-\bm x)
\right\|^2
&=\frac1{\nu^2}\sum_{j=1}^{\nu}
\mathbb E\|X_j-\bm x\|^2\\
&=\frac{\mathbb E\|X\|^2-\|\bm x\|^2}{\nu}
\leq\frac1\nu,
\end{align*}
where the last inequality follows from $\|X\|\leq1$.
Hence, there exist (not necessarily distinct) points
$\bm y_1,\ldots,\bm y_\nu\in\{\pm\v_1,\ldots,\pm\v_M\}$
such that $\left\|\bm x-\frac{1}{\nu}
    \sum_{i=1}^{\nu}\bm y_i\right\|
    \leq \nu^{-1/2}.$

Since $\bm x\in\cV$ was arbitrary, we can cover $\cV$
by placing a ball of radius $\nu^{-1/2}$ at each
possible mean of $\nu$ vectors chosen from
$\{\bm w_1,\ldots,\bm w_{2M}\}$, with repetitions allowed.
Each such mean is determined by the multiplicities
$k_1,\ldots,k_{2M}$ satisfying
\[
k_1+\cdots+k_{2M}=\nu,
\qquad k_j\in\mathbb Z_{\geq0}.
\]
By the stars-and-bars argument, there are at most
$\binom{2M+\nu-1}{\nu}$ distinct means, proving
Equation~\eqref{eq:cover}.
\end{IEEEproof}

Since $M\leq4r$ in Lemma~6, Lemma~7 implies that
$\cV$ can be covered by at most
$K_\nu\triangleq\binom{8r+\nu-1}{\nu}$
balls of radius $\nu^{-1/2}$.
The following lemma shows how a cover by fewer than
$n/2$ such balls yields a lower bound on
$\Gamma_m(n,n-r)$.

\begin{lemma}\label{lem:entropy}
Let $n>r\geq m\geq2$. If an integer $\nu\geq1$ satisfies
\begin{equation}\label{eq:entropy-condition}
    K_\nu<\frac n2,
\end{equation}
then
\begin{equation}\label{eq:entropy-bound}
    \Gamma_m(n,n-r)\geq\frac{n\sqrt\nu}{18r}.
\end{equation}
\end{lemma}
\begin{IEEEproof}
Let $\cC=\ker H$ be an arbitrary real linear $[n,n-r]$
code. We may assume $\Gamma_m(\cC)<\infty$,
since otherwise the bound is trivial.
With $Z_H$ in John position, apply Lemma~\ref{lem:normalize}.
Let
\[
    T\triangleq\{i\in[n]:\xi(\h_i)\leq18r/n\}.
\]
Since $\sum_{i\in[n]}\xi(\h_i)\leq9r$, we have
$|T|\geq n/2$.
Moreover, since $d(\cC)>m$, all columns of $H$ are nonzero.
It follows from Equation~\eqref{eq:normalize} that
\[
    \frac1{\xi(\h_i)}\geq\frac{n}{18r}
    \quad\text{and}\quad
    \frac{\h_i}{\xi(\h_i)}\in\cV
    \qquad\text{for all }i\in T.
\]

By Lemma~\ref{lem:cover}, $\cV$ can be covered by
at most $K_\nu$ balls of radius $\nu^{-1/2}$.
Since $K_\nu<n/2\leq|T|$ by
assumption,
the pigeonhole principle guarantees that two normalized
columns lie in the same ball.
Thus, there exist distinct $i,j\in T$ such that
\[
    \left\|\frac{\h_i}{\xi(\h_i)}
    -\frac{\h_j}{\xi(\h_j)}\right\|
    \leq\frac2{\sqrt\nu}.
\]
Let
\[
    \bm b\triangleq
    \frac{\e_i}{\xi(\h_i)}-\frac{\e_j}{\xi(\h_j)}.
\]
Then $|\supp(\bm b)|=2\leq m$,
$\|\bm b\|_\infty\geq n/(18r)$, and
$\|H\bm b\|\leq2/\sqrt\nu$.
Hence, Equation~\eqref{eq:witness} gives
\[
    \Gamma_m(\cC)
    \geq\frac{2\|\bm b\|_\infty}{\|H\bm b\|}
    \geq\frac{n\sqrt\nu}{18r}.
\]
Taking the infimum over all such codes proves
Equation~\eqref{eq:entropy-bound}.
\end{IEEEproof}

When $a\log n\leq r\leq b\log n$,
Lemma~\ref{lem:entropy} yields the desired lower bound
of order $n/\sqrt r$ provided that we can find a
positive integer $\nu=\Theta(r)$ satisfying
Equation~\eqref{eq:entropy-condition}.

Choose a constant $D_b\geq1$ sufficiently large that
\begin{equation}\label{eq:D}
    \frac{2b}{D_b^2}
    \log\bigl(e(1+8D_b^2)\bigr)<\frac13.
\end{equation}
Such a constant exists since the left-hand side tends
to zero as $D_b\to\infty$.
Let $\nu\triangleq\lceil r/D_b^2\rceil$.
Since $r\geq a\log n$, we have $r\geq D_b^2$
for all sufficiently large $n$, and hence 
$\frac{r}{D_b^2}\leq\nu\leq\frac{2r}{D_b^2}.$
Using the bound
$\binom{N}{k}\leq(eN/k)^k$, we obtain
\begin{align*}
    \log K_\nu
    &\leq\nu\log\bigl(e(1+8r/\nu)\bigr)\\
    &\leq\frac{2r}{D_b^2}
    \log\bigl(e(1+8D_b^2)\bigr)
    <\frac{r}{3b}
    \leq\frac13\log n,
\end{align*}
where the last two inequalities follow from
Equation~\eqref{eq:D} and $r\leq b\log n$, respectively.
Thus, $K_\nu<n^{1/3}<n/2$ for all sufficiently large $n$.
Lemma~\ref{lem:entropy} now yields
\[
    \Gamma_m(n,n-r)\geq\frac{n\sqrt\nu}{18r}
    \geq\frac{n}{18D_b\sqrt r},
\]
which proves the lower bound in Equation~\eqref{eq:log}
with $c_b=1/(18D_b)$.

\subsection{Gaussian Upper Bound}
To derive an upper bound on $\Gamma_m(\cC)$,
we construct a feasible vector for the minimization
problem in Equation~\eqref{eq:dual} using
orthogonal projections.
For $J\subseteq[n]$ with $|J|=m$ and $t\in J$,
let $P_{J,t}$ denote the orthogonal projection
onto $(\Span H_{J\setminus\{t\}})^\perp$.
Define 
\[
\eta_m(H)\triangleq\min_{\substack{|J|=m,t\in J}}
\dist\bigl(\h_t,\Span\{\h_j:j\in J\setminus\{t\}\}\bigr),
\]
where $\dist(\cdot,\cdot)$ is Euclidean distance.
\begin{lemma}\label{lem:upper}
If $\eta_m(H)>0$, then
\begin{equation}\label{eq:upper}
\Gamma_m(\ker H)\leq\frac{2\sqrt n\,\|H\|}{\eta_m(H)}.
\end{equation}
\end{lemma}
\begin{IEEEproof}
For each $J\subseteq[n]$ with $|J|=m$ and $t\in J$, let
$\bldu_{J,t}\triangleq
    \frac{P_{J,t}\bldh_t}{\|{P_{J,t}\bldh_t}\|^2}.$
This vector is feasible in Equation~\eqref{eq:dual} and has
norm at most $1/\eta_m(H)$.
Thus, the Cauchy--Schwarz inequality gives
\begin{align*}
    \Gamma_m(\ker H)&\leq \max_{J,t}2\|{H^T\bldu_{J,t}}\|_1  
    \leq\max_{J,t}2\sqrt{n} \|H^T\bldu_{J,t}\|\\
   &\leq
   2\sqrt{n}\|{H}\|\max_{J,t}\|{\bldu_{J,t}}\|
 \leq
 \frac{2\sqrt n\,\|{H}\|}{\eta_m(H)}.
\end{align*}
\end{IEEEproof}
By Lemma~9, to obtain an upper bound of order
$n/\sqrt r$, it suffices to find a parity-check
matrix $H$ satisfying $\|H\|=O(\sqrt{n/r})$ and
$\eta_m(H)=\Omega(1)$.
We show that a Gaussian matrix satisfies both
conditions with high probability.
\begin{lemma}\label{lem:gaussian}
Let the entries of $H\in\R^{r\times n}$ be independent $N(0,1/r)$
random variables, where $n>r\geq m$. There is an absolute $c>0$ such
that, for every $s\geq0$,
\begin{equation}\label{eq:norm-general}
\Pr\!\left\{\|H\|\geq1+\sqrt{n/r}+s/\sqrt r\right\}
\leq2e^{-cs^2}.
\end{equation}
For every $|J|=m$, $t\in J$, and $0<\varepsilon<1/4$,
\begin{equation}\label{eq:small-ball}
\Pr\!\left\{\dist(\h_t,\Span H_{J\setminus\{t\}})\leq\varepsilon\right\}
\leq(C_m\varepsilon)^{r-m+1},
\end{equation}
where $C_m>0$ depends only on $m$.
\end{lemma}
\begin{IEEEproof}
Equation~\eqref{eq:norm-general} is the Gaussian spectral-norm estimate
in~\cite[Theorem~7.3.1 and Corollary~7.3.3]{Vershynin2018}.
For Equation~\eqref{eq:small-ball}, condition on the $m-1$ columns on
$J\setminus\{t\}$. They are linearly independent almost surely.

Let $P$ denote the orthogonal projection onto
$(\Span H_{J\setminus\{t\}})^\perp$ and let
$d\triangleq r-m+1$. In orthonormal coordinates on the range of $P$,
$\sqrt r\,P\h_t$ is a standard Gaussian vector in $\R^d$.
The Gaussian small-ball estimate~\cite[Exercise~3.1.7]{Vershynin2018}
therefore gives $\Pr\{\|P\h_t\|\leq\varepsilon\}
\leq\left(C\varepsilon\sqrt{r/d}\right)^d.$
Since $r/d\leq m$, taking $C_m\triangleq C\sqrt m$ proves the claim.
\end{IEEEproof}

Assume $a\log n\leq r\leq b\log n$ and choose $H$ as in
Lemma~\ref{lem:gaussian}. Taking $s=\sqrt n$ in
Equation~\eqref{eq:norm-general}, and using $r<n$, gives
\begin{equation}\label{eq:norm}
\Pr\{\|H\|>3\sqrt{n/r}\}\leq2e^{-cn}.
\end{equation}
A union bound over all $m\binom nm$ choices of $J,t$ in
Equation~\eqref{eq:small-ball} gives
\begin{align}
\Pr\{\eta_m(H)\leq\varepsilon\}
&\leq m\binom nm(C_m\varepsilon)^{r-m+1}\nonumber\\
&\leq mn^m(C_m\varepsilon)^{r-m+1}.
\label{eq:union}
\end{align}
Choose $0<\varepsilon<1/4$ so that
$C_m\varepsilon\leq\exp(-(m+2)/a)$. 

Since $r\geq a\log n$,
we derive that $(C_m\varepsilon)^{r-m+1}
\leq e^{(m+2)(m-1)/a}n^{-(m+2)}.$
Thus the right-hand side of Equation~\eqref{eq:union} is
$O_{a,m}(n^{-2})$. 

Since $H$ has full row rank
almost surely, Lemma~\ref{lem:upper} and Equations
\eqref{eq:norm}--\eqref{eq:union} imply that,
with probability $1-O_{a,m}(n^{-2})$,
\[
\Gamma_m(n,n-r)\leq\Gamma_m(\ker H)
\leq\frac6{\varepsilon}\frac n{\sqrt r},
\]
which proves the upper bound in Equation~\eqref{eq:log}
and completes the proof of Theorem~\ref{thm:log}.

\section{Polynomial Redundancy}\label{sec:poly}
Fix $m$, $\alpha$, $a$, and $b$ as in Theorem~\ref{thm:poly},
and suppose $an^\alpha\leq r\leq bn^\alpha$.
By monotonicity in $m$ and the single-error detection
bound~\cite{Li2026}, we have
\[
\Gamma_m(n,n-r)\geq\Gamma_1(n,n-r)
\overset{\text{\cite[Theorem~7]{Li2026}}}{=}
2\left\lceil\frac nr\right\rceil.
\]

For the upper bound, recall that
$\ell=\lfloor1/\alpha\rfloor$ and $L=\ell(m-1)+1$.
The $(m-1)$-disjunct matrix $H^{\mathrm{KS}}$
obtained from Construction~\ref{con:KS} has
$Lq_0<r$ rows, $N=q_0^{\ell+1}\geq n$ columns,
and constant row weight $N/q_0$.

Let $H_0$ be the submatrix obtained by selecting
$n$ columns of $H^{\mathrm{KS}}$ uniformly at random
without replacement.
Since deleting columns preserves $(m-1)$-disjunctness,
it remains to control the maximum row weight of $H_0$ with high probability.
\begin{lemma}\label{lem:ks-random}
Let $\rho$ denote the maximum row weight of $H_0$.
Then
\begin{equation}\label{eq:row-tail}
\Pr\!\left\{\rho\geq\frac{2n}{q_0}\right\}
\leq Lq_0\exp\!\left(-\frac{n}{3q_0}\right).
\end{equation}
\end{lemma}
\begin{IEEEproof}
Each row of $H^{\mathrm{KS}}$ contains $q_0^\ell$ ones
among $N=q_0^{\ell+1}$ entries. Thus the weight $X_i$
of row $i$ in $H_0$ is hypergeometric with mean 
$\mu\triangleq\mathbb E X_i
=\frac{nq_0^\ell}{N}=\frac{n}{q_0}.$

The hypergeometric Chernoff bound~\cite{Chvatal1979} gives $\Pr\{X_i\geq2\mu\}
\leq(e/4)^\mu\leq\exp(-\mu/3).$
A union bound over all $Lq_0$ rows yields 
\begin{align*}
    \Pr\{\rho\geq2\mu\}
\leq\sum_{i=1}^{Lq_0}\Pr\{X_i\geq2\mu\}
\leq Lq_0\exp(-\mu/3),
\end{align*}
which proves  Equation~~\eqref{eq:row-tail}.
\end{IEEEproof}

By  Equation~~\eqref{eq:q}, we have $r/(2L)<q_0<r/L$.
It follows from Lemma~\ref{lem:ks-random} that
\begin{align*}
\Pr\left\{\rho\geq4L\frac nr\right\}
&\leq Lq_0\exp\!\left(-\frac{n}{3q_0}\right)
\nonumber\leq r\exp\!\left(-\frac{Ln}{3r}\right).
\end{align*}
Since $r\leq bn^\alpha$ and $0<\alpha<1$,
the last expression is at most $e^{-cn^{1-\alpha}}$
for some constant $c>0$ and all sufficiently large $n$.

Since $\operatorname{rank}H_0\leq Lq_0<r<n$, we can
extend a basis of the real row space of $H_0$ to a set
of $r$ linearly independent vectors in $\R^n$.
Let $H\in\R^{r\times n}$ be the matrix whose rows
are these vectors.
Then $\dim\ker H=n-r$ and $\ker H\subseteq\ker H_0$.

With probability at least $1-e^{-cn^{1-\alpha}}$,
we have $\rho<4Ln/r$.
On this event, the monotonicity of $\Gamma_m$ under
passage to subcodes and Lemma~\ref{lem:disjunct} yield
\[
\Gamma_m(n,n-r)
\leq\Gamma_m(\ker H)
\leq\Gamma_m(\ker H_0)
\leq2\rho<8L\frac nr,
\]
which proves the upper bound in Equation~\eqref{eq:poly}
and completes the proof of Theorem~\ref{thm:poly}.


\section*{Acknowledgment}
\emph{Generative-AI use disclosure:} ChatGPT (OpenAI) assisted with
exposition and with simplifying the proofs in Sections~\ref{sec:log}
and~\ref{sec:poly}. The authors take full responsibility for the manuscript.


\end{document}